\documentclass{article}

\usepackage{PRIMEarxiv}

\usepackage[utf8]{inputenc} 
\usepackage[T1]{fontenc}    
\usepackage{hyperref}       
\usepackage{url}            
\usepackage{booktabs}       
\usepackage{amsfonts}       
\usepackage{nicefrac}       
\usepackage{microtype}      
\usepackage{lipsum}
\usepackage{fancyhdr}       
\usepackage{graphicx}       
\graphicspath{{media/}}     
\usepackage{amsmath}
\usepackage{algorithm}
\usepackage{algorithmic}
\usepackage{subcaption}
\usepackage{multirow}
\usepackage{float}
\usepackage{natbib}
\usepackage{tabularx}
\usepackage{booktabs}
\usepackage{threeparttable}

\title{Developing Traffic Signal Digital Shadows from Roadside LiDAR and SPaT Data: Automated Network Reconstruction and Vehicle Trajectory Replay}

\author{
Justice Adjei Owusu \\
 Department of Computational Data Science and Engineering\\
  North Carolina A\&T State University\\
  Greensboro, NC, USA\\
  \texttt{jadjeiowusu1@aggies.ncat.edu}\\
   \And
Ali H. A. Al-dabbagh \\
 Department of Electrical Engineering\\
  North Carolina A\&T State University\\
  Greensboro, NC, USA\\
  \texttt{ahaldabbagh@ncat.edu}\\
   \And
 Bijoy Bhowmik \\
 Department of Electrical Engineering\\
  North Carolina A\&T State University\\
  Greensboro, NC, USA\\
  \texttt{bbhowmik@aggies.ncat.edu}\\
   \And
  Gurcan Comert\\
  Department of Computational Data Science and Engineering\\
  North Carolina A\&T State University\\
  Greensboro, NC, USA\\
  \texttt{gcomert@ncat.edu}\\
    \And
  Ali Karimoddini\\
  Department of Electrical Engineering\\
  North Carolina A\&T State University\\
  Greensboro, NC, USA\\
  \texttt{akarimod@ncat.edu} \\
}

\begin{document}
\maketitle

\begin{abstract}
In this paper, we present a pipeline that builds a traffic microsimulation model of a signalized intersection with roadside Light Detection and Ranging (LiDAR) and Signal Phase and Timing (SPaT) data. The proposed pipeline implemented in Simulation of Urban Mobility (SUMO) an open-source traffic micro-simulation platform, where the traffic model of the intersection is constructed and observed traffic movements are replayed in the simulation. The road geometry, junction center, lane configuration, and stop bar positions are extracted from vehicle detections. The filtered vehicle tracks are translated into simulated vehicles and observed signal states are mapped to the corresponding vehicle trajectories. The proposed pipeline works as a digital shadow of the physical intersection with data flowing in one direction from the intersection to the simulation model in an offline manner.
Six recordings of 30 minutes were used to assess the performance of the pipeline at the intersection of East Market Street and Dudley Street, Greensboro, NC, USA. 99.4\% of the trajectories were completed with a position  root mean squared error (RMSE) between 0.76 meters (m)  and 0.99 meters across recordings. The pipeline was able to produce 3{,}032 vehicles trajectories on a single reconstructed network from the recordings. 95\% of the trajectories were within 1.9\,meters of their observed position. The accuracy of the vehicle count estimates from the LiDAR data against manual vehicle count estimates from camera recordings was 93.7\% on average across three recordings. The Waiting times from the replay matched the waiting times in the recordings. In one recording, an approach with 21\,\% green time had an average waiting time of 14.0\, seconds, compared to 2.0-2.3\, seconds for approaches that had 64\,\% green time. These results demonstrate that fixed roadside sensing can anchor a simulation network and its demand with limited manual adjustments.
\end{abstract}


\section{Introduction}
Signalized intersections are high-risk environments, driving a disproportionate share of severe crashes and near-miss events, underscoring the need to understand real vehicle behavior: speeds, trajectories, and timing relative to signal phases to improve safety \citep{lefevre2014}. Sensor-rich field deployments (LiDAR, radar, cameras) provide per-vehicle trajectory data at high temporal resolution, revealing detailed kinematics that complement simulation pipelines that rely on hand-authored or crowd-sourced geometry \citep{so2015}. Fixed roadside sensing continuously synchronizes simulation geometry, dynamic demand, and signal timing with live field conditions \citep{wang2025}. Real-world trajectory data are essential for validating and calibrating intersection models and safety analyses \citep{li2023}.

Microsimulation tools, SUMO, VISSIM, and AIMSUN, enable controlled evaluation of intersection operations and signal timing. Fixed-infrastructure sensing deployments produce rich per-vehicle trajectories (position, velocity, heading, class) at high rates, yet the common pipeline collapses them into aggregate statistics, such as volume and speed distributions, rather than integrating them into simulation networks \citep{li2024}. Prior roadside LiDAR deployments have demonstrated reliable per-vehicle detection and tracking across approach lanes \citep{zhang2019trr}, and counting accuracies of 85-98\% per direction compared to video benchmarks \citep{zhang2022counting}, yet have not produced replayable simulation environments from the same sensor data. Similarly, multi-sensor roadside radar deployments have demonstrated corridor-level trajectory extraction \citep{schrader2024}, but without the geometric reconstruction and simulation injection that intersection-level analysis requires.

Manual digitization and OpenStreetMap import are the two dominant approaches to simulation network construction. In this work, the network is instead reconstructed from the trajectories recorded by the fixed sensor deployment. A widely accepted taxonomy classifies physical-digital integration into three levels based on automated data exchange: a \emph{digital model} lacks automated data flow; a \emph{digital shadow} provides unidirectional data flow from the physical system to its digital representation; and a \emph{digital twin} requires bidirectional automated exchange \citep{kritzinger2018,douthwaite2021}. While some definitions require this closed-loop actuation back to the physical entity, others emphasize the standalone value of the shadow as an analytics and monitoring substrate for future twins without demanding immediate actuation \citep{saracco2019,ladj2021,semeraro2021}.
For the signalized intersection, the physical layer consists of roadside sensors, the roadside unit (RSU) tied to the signal controller, and traversing vehicles. This work constructs and validates the physical-to-virtual data pipeline, in which network geometry, coordinate transforms, dynamic vehicle trajectories, and signal phase states are generated directly from fixed LiDAR and RSU streams via scripted processing. Fixed sensor positions allow site-level parameters to be calibrated once and reused across sessions.

We present a physical-to-virtual data framework, LiDAR-to-SUMO.  The framework is applied to a four-approach signalized intersection at East Market Street and Dudley Street in Greensboro, North Carolina, with the network geometry derived from detections pooled across multiple recording sessions at different times of day.
\noindent The contributions of this work are as follows:
\begin{enumerate}
    \item An empirical network generation method that derives road axis orientation, lane structure, and junction location from pooled LiDAR vehicle detections using singular value decomposition. A single geometry was generated and validated across different times of day.

    \item Vehicle placement is done through the Traffic Control Interface (TraCI) API, the programming interface of SUMO. Each vehicle is then placed in the SUMO at each 0.1 second time step (i.e., 10 Hertz, the full output rate of the sensor). A trajectory replay pipeline which reads in per-vehicle kinematic trajectories (i.e., position, velocity, and heading) from the recorded sensor data (ROS2 bag files). The \texttt{moveToXY} function in TraCI allows the user to specify a vehicle's position directly by giving its $x$-$y$ coordinates.

    \item An empirical coordinate transform which models the spatial offset introduced when SUMO's network compiler \texttt{netconvert} shifts the network origin. This enables accurate alignment of the LiDAR and SUMO coordinate spaces. 
\end{enumerate}

\section{Related Works}
\label{lit}
\subsection{Digital twins in transportation}
Digital twins have been studied extensively for urban systems \citep{huzzat2025,tao2026,jiang2024}, but their use in transportation is less mature. Reviews identify the Internet of Things (IoT), machine learning, and cyber-physical systems as key enablers, with real-time synchronization and interoperability as open challenges \citep{huzzat2025,tao2026}.

In transportation, most work targets freeways and simulation-based twins. \textit{Fu et al.} \citep{fu2023} propose a three-layer framework combining an IoT-based physical system, a SUMO engine, and a data-driven cyber system for freeway monitoring and control. \textit{kusic et al.} \cite{kusic2023} keep a SUMO model of a motorway near Geneva synchronized with roadside counts, speeds, and categories through TraCI, although the path from the virtual model back to the physical roadway is only conceptual. At signalized intersections, \textit{Dasgupta et al.}\cite{dasgupta2023} propose a SUMO-based twin for adaptive signal control but evaluate it with simulated demand rather than measurements. \textit{Afshari et al.}\cite{afshari2025} connect roadside LiDAR trajectories to VISSIM to calibrate driving-behavior parameters and support surrogate-safety analysis, but the network is built manually, with lane polygons mapping LiDAR coordinates to links and lanes. Other twins address crash detection \citep{qu2024}, evacuation planning \citep{han2025}, and traffic-volume estimation where direct counts are unavailable \citep{taiwo2026}.

Existing studies therefore import network geometry, construct it manually, or rely on simulated demand. This work instead derives the network geometry, the sensor-to-simulation coordinate transform, the vehicle trajectories, and the signal phase state from fixed LiDAR and RSU data.

\subsection{Microsimulation and infrastructure-based sensing}
SUMO, VISSIM, TransModeler, and AIMSUN are standard tools for intersection analysis, signal timing, and co-simulation \citep{liang2025,ye2021}. SUMO's open architecture and TraCI interface make it well-suited to programmatic control of simulation state \citep{liang2025,huch2023}. Calibration typically adjusts car-following, lane-changing, and gap-acceptance parameters to match observed travel time, queue length, and throughput \citep{ye2021}. It cannot, however, compensate for systematic errors in lane width, road axis orientation, or junction center location, so the accuracy of the underlying network geometry is a prerequisite that is rarely examined.

Roadside LiDAR, radar, and camera systems are widely used for monitoring, classification, and trajectory extraction \citep{han2023,xu2023}. LiDAR gives precise 3D tracks without illumination dependency, radar is robust in adverse weather, and fusing the two improves detection and classification \citep{han2023,johnson2017}. Infrastructure LiDAR yields per-vehicle position, velocity, heading, and class at 10--20~Hz \citep{zhang2019trr}, and multi-sensor roadside radar supports corridor-level trajectory extraction \citep{schrader2024}. Counting accuracy against video has been reported at 85-98\% per direction, with 94.74\% overall \citep{zhang2022counting}, which is the benchmark for the counts reported here. Despite this, infrastructure LiDAR is mostly used for aggregate statistics such as volumes, speed distributions, and turning percentages, not for injecting per-vehicle trajectories into a simulator. The present framework replays full-resolution LiDAR tracks into SUMO via TraCI without intermediate aggregation.

\subsection{Real-to-sim transfer and signal-aware simulation}
Data-driven scenario generation and real-to-sim transfer learn realistic agents and traffic scenes from real data, mainly for driving-policy training and to narrow the simulated-to-real sensor gap \citep{johnson2017,huch2023}
These techniques can generate realistic scenarios for a driving task, however, they do not generate the road network for a specific intersection based on observations. Trajectories and signal phases of vehicles at this intersection are then filled into the generated network. The geometry of the road network (road axes, number and width of lanes, medians, stop bars, and center of the intersection) is generated based on the spatial distribution of vehicle detection at one intersection. These messages are transmitted by roadside units following the SAE J2735 standard of the Society of Automotive Engineers. Signal Phase and Timing (SPaT) messages describe the current state and remaining time of a traffic signal and Map Data (MAP) messages describe the geometry of lanes of an intersection. The observed signal phase can be linked to each trajectory for an analysis that is dependent on the signal phase. The information on the current signal state and the remaining time of the signal are stored in the SPaT and MAP messages \citep{liang2025}. SAE J2735 defines the message set for vehicle to everything (V2X) communications. Simulations using SPaT and MAP data is now needed for the evaluation of connected and automated vehicles \citep{kong2023}.

\section{System Overview and Sensor Configuration}

\subsection{Site and deployment}
This is a four-approach signalized intersection at East Market Street and Dudley Street, Greensboro, North Carolina, operating under a dual-ring signal plan with dedicated north–south and east–west phases. The City of Greensboro signalization drawing for this intersection is numbered GBO-098. The intersection geometry includes a concrete median separating opposing directions on the east and west approaches. A field survey confirmed the following lane configuration. The intersection had four arms, designated according to the side from which each arm extended; N3 (north), S3 (south), E3 (east), and W4 (west). There were 4 ingress lanes and 2 egress lanes on the W4 arm. Each of the arms had ingress lanes that were used by vehicles to travel into the intersection and egress lanes that were used by vehicles to travel out of the intersection. Each of the N3, S3, and E3 arms had 3 ingress lanes and 2 egress lanes. There were a total of 13 ingress lanes and 8 egress lanes at the intersection. An aerial view of the East Market Street and Dudley Street intersection with sensors, camera and a cabinent is shown in Figure \ref{fig:satellite} below.

\begin{figure*}[h]
    \centering
    \includegraphics[width=0.8\linewidth]{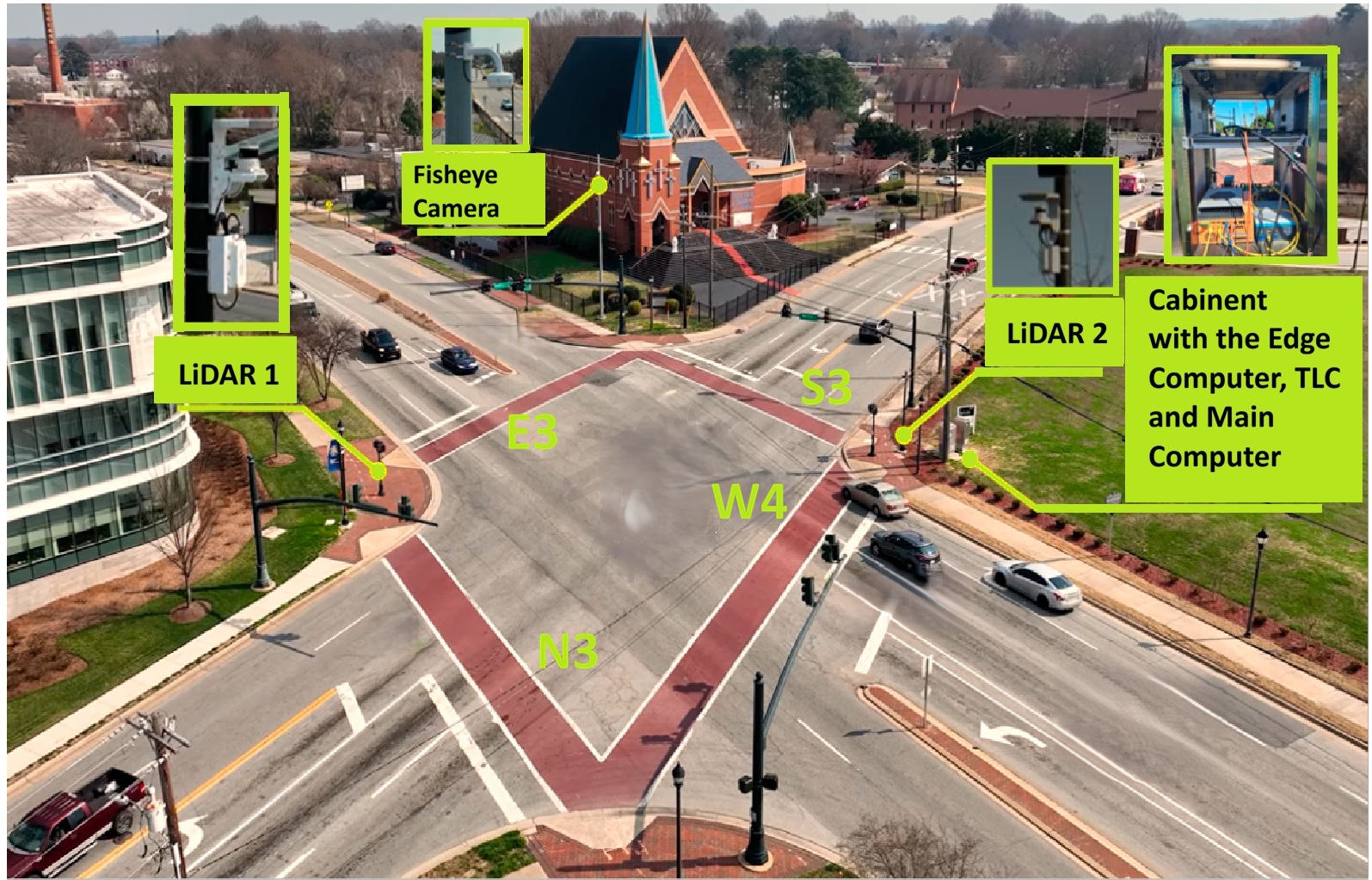}
    \caption{Aerial view of the East Market Street and Dudley Street signalized intersection, Greensboro, with sensor installation}
    \label{fig:satellite}
\end{figure*}

\subsection{Sensor configuration }
A fixed-infrastructure sensing platform is deployed at the intersection, comprising three complementary modalities.

\textbf{LiDAR:} Two Ouster LiDAR units are mounted on fixed poles at the northeast and southwest corners, providing overlapping 128-channel 3-D point cloud coverage of all four approach corridors. The two sensor streams are fused at the ROS 2 level, publishing a unified object list on the \texttt{\small /ouster/ raw\_objects} topic as JSON-serialized messages in a single reference frame. Each record includes $ position (x, y, z), velocity (v_x, v_y)$, heading, vehicle class, and LiDAR point count.

\textbf{Radar:} Four Smartmicro radar units are deployed, one per approach. Although radar data are available, this paper focuses exclusively on LiDAR to evaluate the sufficiency of a single modality.

\textbf{RSU/SPaT:} A Roadside Unit (RSU) connected directly to the signal controller broadcasts Signal Phase and Timing (SPaT) messages over ROS 2 on the /obu/spat/phases topic. Each message carries the current phase state (RED, GREEN, YELLOW) and the countdown timer for each of the eight signal groups of signal controller (drawing GBO-098).

\subsection{Data collection}
All sensor streams are recorded simultaneously into rosbag2 SQLite3 archives. rosbag2 is the data recording and playback format used by ROS~2 (Robot Operating System 2) which serializes timestamped sensor messages into an SQLite3 database. Six recordings, each 30 minutes in duration, were recorded on June 25th and June 26th 2026, at the times given in Table~\ref{tab:recordings}. Two recordings were taken during midday (12:05-13:05), one during the late afternoon (16:35-17:05), one during the evening (21:05-21:35), one during the night (01:35-02:05) and one during the early morning (07:35-08:05), and were pooled to derive the network geometry. Table~\ref{tab:recordings} summarizes the recording windows. A track is a sequence of LiDAR detections that the sensor's tracker assigns to one vehicle. The number of tracks is the number of vehicles that remain after applying the filters described in section \ref{sec:network}, thus class filtering, ghost-detections removal, and filtering out vehicles that do not pass through the junction or enter the junction. There are 3032 tracks in total in the six recordings.
Together, the six recordings provide 3 hours of observation at 10\,Hz, yielding approximately 550{,}000 LiDAR object records and 108{,}000 SPaT records.

\begin{table}[htbp]
  \centering
  \caption{Recording Windows}
  \label{tab:recordings}
  \footnotesize
  \setlength{\tabcolsep}{8pt}
  \begin{tabular}{@{}llcr@{}}
    \toprule
    \textbf{Recording} & \textbf{Date and Time} & \textbf{Duration (min)} & \textbf{Tracks} \\
    \midrule
    \texttt{rosbag2\_2026\_06\_25\_000} & Jun 25, 12:05--12:35 & 30 & 602 \\
    \texttt{rosbag2\_2026\_06\_25\_001} & Jun 25, 12:35--13:05 & 30 & 590 \\
    \texttt{rosbag2\_2026\_06\_25\_009} & Jun 25, 16:35--17:05 & 30 & 619 \\
    \texttt{rosbag2\_2026\_06\_25\_018} & Jun 25, 21:05--21:35 & 30 & 483 \\
    \texttt{rosbag2\_2026\_06\_25\_027} & Jun 26, 01:35--02:05 & 30 & 312 \\
    \texttt{rosbag2\_2026\_06\_25\_039} & Jun 26, 07:35--08:05 & 30 & 426 \\
    \bottomrule
  \end{tabular}
\end{table}

\subsection{Pipeline overview}
The pipeline proceeds in five stages, each building on the outputs of the previous:

\begin{itemize}
    \item \textbf{Sensing:} LiDAR object lists, RSU SPaT messages, and camera video recorded to rosbag2 SQLite archives.
    \item \textbf{Extraction:} vehicle detections extracted to parquet, ghost detections removed, and the SPaT index built
    \item \textbf{Network generation:} road axes and junction center from the spatial distribution of detections, then lanes, stop bars, and junction outline compiled with \texttt{netconvert}
    \item \textbf{Trajectory extraction:} approach classification, junction-passage and ingress filtering, and SPaT state at entry
    \item \textbf{SUMO replay:} trajectory replay via TraCI with waiting-time extraction
\end{itemize}

\begin{figure*}[h]
    \centering
    \includegraphics[width=0.8\linewidth]{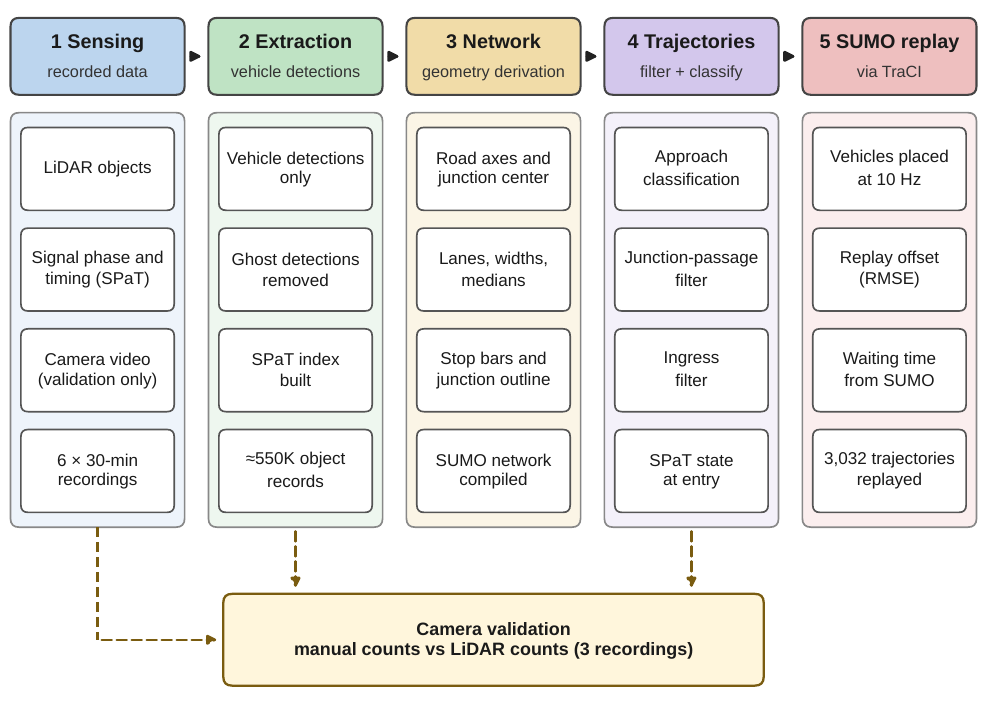}
    \caption{Pipeline Architecture Diagram}
    \label{fig:pipeline}
\end{figure*}

\noindent All five stages run offline on recorded data. Camera counts validate the LiDAR detections for three of the six recordings. Figure~\ref{fig:pipeline} illustrates the end-to-end LiDAR-to-SUMO pipeline, from raw rosbag2 recording through SUMO trajectory replay and waiting-time extraction.

\section{Sensor-Anchored Network Generation}
\label{sec:network}

\subsection{Raw detection extraction and filtering}
\label{sec:extraction}
Each rosbag2 archive is accessed directly as an SQLite3 database. Each detected object contributes one record with fields: ROS timestamp $t$ (nanoseconds), integer track ID, position $(x,y,z)$, velocity $(v_x,v_y)$, speed $s=\sqrt{v_x^2+v_y^2}$, vehicle class, and LiDAR point count $n_{\text{pts}}$. Two filters are applied sequentially: only VEHICLE and LARGE\_VEHICLE objects are retained, and detections with npts = 0 are discarded as ghost extrapolations unsupported by LiDAR evidence.

\subsection{Approach corridor classification}
\label{sec:classification}
The four approach corridors are identified by a position quadrant classifier applied to each detection $\mathbf{p}_i = (x_i, y_i)$ in the LiDAR sensor frame:

\begin{equation}
  \text{approach}(\mathbf{p}_i) =
  \begin{cases}
    \text{N3} & \text{if } |x_i| \geq |y_i|,\ x_i > 0 \\
    \text{S3} & \text{if } |x_i| \geq |y_i|,\ x_i \leq 0 \\
    \text{W4} & \text{if } |x_i| < |y_i|,\ y_i > 0 \\
    \text{E3} & \text{if } |x_i| < |y_i|,\ y_i \leq 0
  \end{cases}
  \label{eq:quadrant}
\end{equation}
 
\noindent For detections within 8\,m of the origin, where position alone is insufficient, the velocity heading angle
$\phi_i=\text{atan2}(v_{y,i},v_{x,i})$ is used instead:
 
\begin{equation}
  \text{approach}_{\text{near}}(\mathbf{p}_i) =
  \begin{cases}
    \text{S3} & \text{if } |\phi_i| \geq 135^\circ \\
    \text{W4} & \text{if } 45^\circ \leq \phi_i < 135^\circ \\
    \text{N3} & \text{if } |\phi_i| < 45^\circ \\
    \text{E3} & \text{otherwise}
  \end{cases}
  \label{eq:near}
\end{equation}

\subsection{Road axis and junction center estimation}
The network's road axes and junction center are derived empirically from vehicle detections using singular value decomposition (SVD). Detections are restricted to $s_i \geq 1.0$~m/s and $15 \leq \lVert \mathbf{p}_i \rVert \leq 80$~m to exclude near-stationary and out-of-range detections from the fit. The LiDAR sensor frame is rotated 90$^\circ$ clockwise relative to true compass directions, consistent with the field survey.

The junction center $\mathbf{j}\in\mathbb{R}^2$ is estimated as the least-squares intersection of the four road axes. Each approach $k$ defines a line through $\bar{\mathbf{p}}_k$ in direction $\mathbf{d}_k$, with projection matrix $\mathbf{A}_k=\mathbf{I}-\mathbf{d}_k\mathbf{d}_k^\top$.Minimizing the sum of squared perpendicular distances yields:

\begin{equation}
  \left(\sum_k\mathbf{A}_k\right)\mathbf{j}
  =\sum_k\mathbf{A}_k\bar{\mathbf{p}}_k
  \label{eq:junction}
\end{equation}

\noindent The equation was solved using the Moore-Penrose pseudoinverse, and this produced the least squares estimate for the junction center even when the axes of the road were almost parallel. The singular value decomposition (SVD) fit gives the initial axes and junction center. The axes were then adjusted manually against the lane positions. This was done to keep vehicles turning right on the road network. Table~\ref{tab:geometry} reports the adjusted axes used to build the network and the junction center.

\begin{table}[h]
  \centering
  \caption{Road Axis Orientations and Junction Center}\label{tab:geometry}
  \begin{threeparttable}
    \begin{tabular}{@{}lrr@{}}
      \toprule
      Approach & Axis orientation ($^\circ$) & Detections used\tnote{a} \\
      \midrule
      N3 &   26.06 &  43{,}100 \\
      S3 & $-$155.89 & 117{,}050 \\
      E3 &  $-$95.24 & 130{,}832 \\
      W4 &   83.46 & 161{,}782 \\
      \midrule
      \multicolumn{3}{l}{Junction center: $\mathbf{j} = (3.52,\ 2.91)$~m (LiDAR sensor frame)} \\
      \bottomrule
    \end{tabular}
    \begin{tablenotes}
      \footnotesize
      \item[a] Detections in the initial SVD fit.
    \end{tablenotes}
  \end{threeparttable}
\end{table}

\subsection{Lanes, stop bars, and junction outlines}
\begin{figure*}[h]
  \centering
\includegraphics[width=0.9\textwidth]{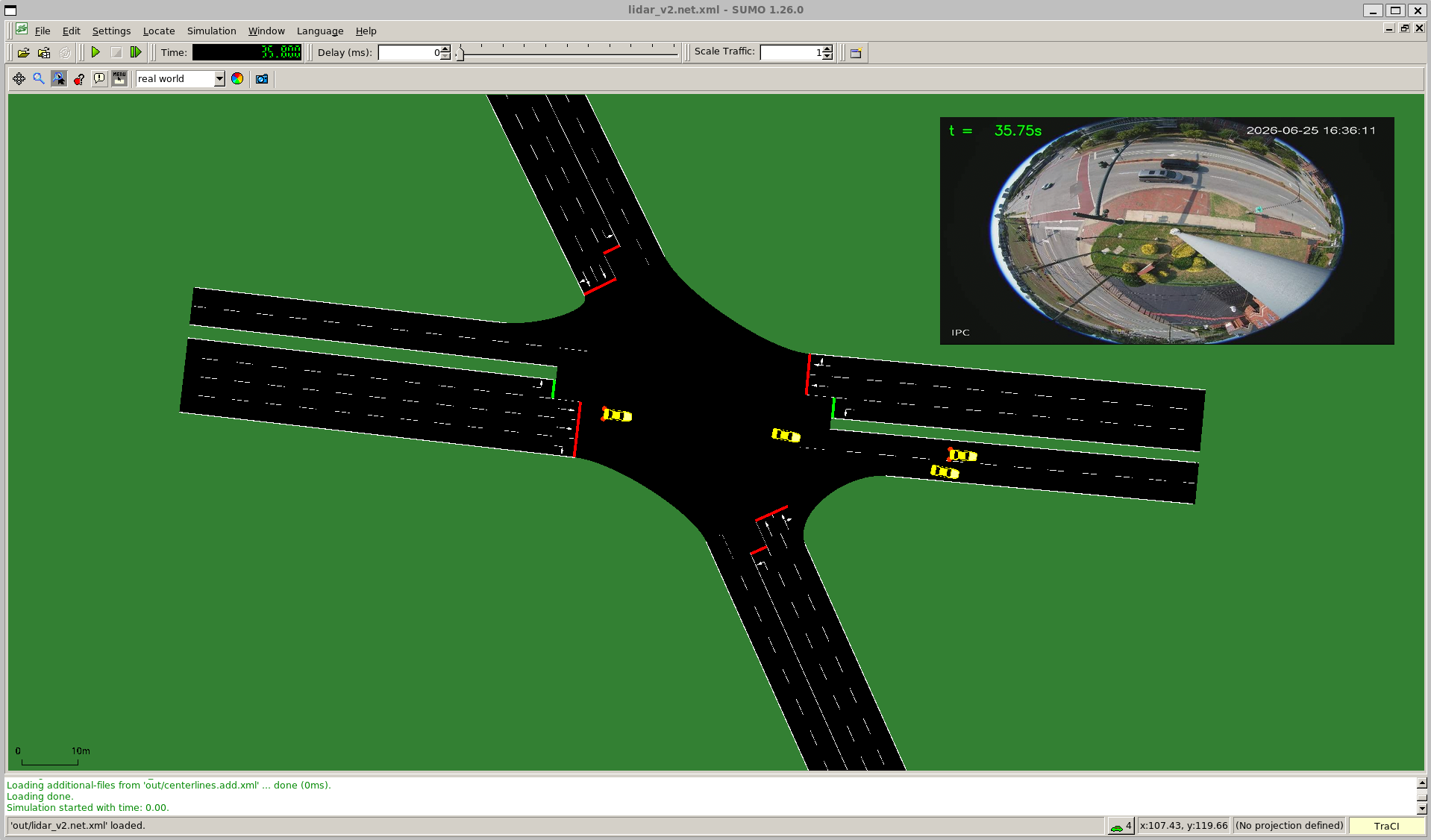}
  \caption{SUMO network: lanes, stop bars, and junction outline with corresponding camera view at the top right.}
  \label{fig:network}
\end{figure*}

Lane geometry was derived from the detections. The lateral positions of vehicles give the number of lanes, the lane width and the median for each approach.  Stop bars are measured from where vehicles stop, except on E3 and W4, where they were adjusted to factor in the sharp turning curve. The innermost lanes were also adjusted on each approach to match the actual intersection fit so that turning vehicles stay on the road surface. Figure \ref{fig:network} shows the resulting network.


\subsection{SUMO network generation and coordinate normalization}
\label{sec:sumo_network} 
\texttt{netconvert} normalizes the network origin during compilation, introducing a constant offset $(\Delta x,\Delta y)$ = $(79.93, 86.72)$ $m$. The compiled network has 5 nodes and 8 directed edges. The coordinate transform between sensor and simulation spaces is: 
\begin{equation}
  \mathbf{p}^{\text{SUMO}} = \mathbf{p}^{\text{LiDAR}} + (79.93,\;86.72)
  \label{eq:transform}
\end{equation}

\section{Trajectory Extraction and Replay}
\label{sec:trajectory_extraction}
\subsection{Track ID stability analysis}
\label{sec:stability}
Three tests on the tracker output of the six recordings indicate largely continuous tracking by the Ouster tracker, which assigns an integer track ID to each detected object.

\textbf{Continuity:} 99.98\% of consecutive frame pairs have temporal gaps below 2.0\,s and position jumps below 5.0\,m.
 
\textbf{Spatial uniqueness:} At 1-second intervals over the recording, two distinct track IDs occupy positions within 3.0\,m of each other in 2.9\% of intervals, which may reflect duplicate detections of one vehicle or closely spaced vehicles in queues.

\textbf{Through-movement continuity:} Of the 1,597 tracks that pass within 10\,m of the junction center, 91.2\% maintain a single ID without a gap of 2.0\,s or more or a jump of 5.0\,m or more. The remaining 8.8\% contain a break, consistent with the occasional track fragmentation discussed in Section~\ref{sec:count_accuracy}.

\subsection{Through-movement trajectory construction}
Trajectories are built from the filtered detections of Section \ref{sec:extraction} by grouping all detections with a common track ID, sorting by timestamp, and applying two filters in sequence:
\begin{enumerate}
  \item \textbf{Junction passage:} retain tracks where the minimum distance from the junction center falls within an empirically derived approach-specific threshold. The thresholds for E3, N3, S3, and W4 are 35 m, 36 m, 40 m, and 61 m, respectively.
  \item \textbf{Ingress filter:} retain only tracks whose velocity at first detection points toward the junction center (positive dot product between velocity vector and vector from vehicle to junction). For near-stationary vehicles $(\text{speed} < 0.5~\text{m/s})$, where heading is unreliable, this filter is bypassed, and junction passage alone confirms ingress.
\end{enumerate}

\begin{table}[h]
  \centering
  \caption{Network parameters per approach}
  \label{tab:network_params}
  \footnotesize
  \setlength{\tabcolsep}{8pt}
  \begin{tabular}{@{}lccccc@{}}
    \toprule
    Approach & Lanes in & Lanes out & Lane width (m) & Median (m) & Stop bar (m) \\
    \midrule
    N3 & 3 & 2 & 3.15 & 0.00 & 22.80 \\
    S3 & 3 & 2 & 3.15 & 0.00 & 26.00 \\
    E3 & 3 & 2 & 3.65 & 2.00 & 19.50 \\
    W4 & 4 & 2 & 3.30 & 2.40 & 19.50 \\
    \bottomrule
  \end{tabular}
\end{table}

\subsection{SPaT state integration}
The signal state at zone entry for each trajectory is determined from the RSU SPaT record recorded on the /obu/spat/phases topic. Signal groups are mapped to approaches based on empirical phase sequencing: groups 1–2 (Market east–west), groups 3–4 (S3), groups 5–6 (Market west–east), and groups 7–8 (N3).

\subsection{Coordinate transform and heading conversion}
\label{sec:coord}
Vehicle positions are transformed from LiDAR to the SUMO frame using Eqn.~\eqref{eq:transform}. The heading angle is converted from standard mathematical convention to SUMO geographic bearing:
 
\begin{equation}
  \psi^S=(90^\circ-\psi^L)\bmod 360^\circ
  \label{eq:bearing}
\end{equation}

\subsection{Vehicle spawning and kinematic enforcement}
\label{sec:spawning}
At each simulation step $\tau$, trajectories are spawned via \texttt{\small traci.vehicle.add()}. Two behavioral overrides are applied immediately: \texttt{setSpeedMode(0)} disables signal compliance, safe-distance enforcement, and speed limits;  \texttt{setLane- ChangeMode(0)} disables autonomous lane changes. The vehicle is placed at its LiDAR position via \texttt{moveToXY(keepRoute=0)} for the first half of each track and \texttt{moveToXY(keepRoute=2)} for the second half, which prevents erroneous snapping to ingress lanes during egress.

\section{Results and Validation}
\label{sec:results}
\subsection{Dataset summary}
Six 30-minute recordings collected on June 25–26, 2026, at different times of the day, yield a combined dataset at the East Market Street and Dudley Street intersection. Table \ref{tab:recordings} summarizes the recording windows and track counts. After ghost-detection removal and through-movement filtering, the six recordings collectively yield 3,032 junction-passing ingress trajectories across all four approaches, at throughput rates ranging from 10.4 vehicles/minute (01:35 recording) to 20.6 vehicles/minute (16:35 recording). 

\subsection{Vehicle Count Accuracy Against Camera Ground Truth}
\label{sec:count_accuracy}
Table~\ref{tab:count_parity} compares manual camera ground truth with the LiDAR detections for the three camera-validated recordings. Each LiDAR track is replayed once, so SUMO replay counts equal the LiDAR counts by construction, and the comparison validates the LiDAR input layer. On the E3 approach, LiDAR accuracy reaches 97.9\%, 98.5\%, and 100\% across the three intervals. On the S3 approach, accuracy is 97.6\%, 86.5\%, and 81.8\%, representing absolute count discrepancies of 2, 14, and 2 vehicles against ground-truth totals of 83, 104, and 11, respectively. The S3 undercount during the recording 009 window (16:35--17:05) is consistent with tracker fragmentation under dense corridor queuing.

Overall ground truth-to-LiDAR accuracy across all validated windows is 93.7\%, the mean of the six approach-recording accuracies. Two of the six values come from very small samples (11 and 10 vehicles in recording 027). The mean is consistent with the 94.74\% benchmark reported by 
\citep{zhang2022counting} for roadside LiDAR counting validation.

\begin{table*}[t]
  \centering
  \begin{threeparttable}
  \caption{Ground truth (camera count) vs. LiDAR Vehicle Count Comparison}\label{tab:count_parity}
    \begin{tabular}{@{}llrrrr@{}}
      \toprule
      Recording & Approach & Ground truth & LiDAR & Abs. Diff. & Accuracy (\%) \\
      \midrule
      000 (12:05--12:35) & S3 & 83  & 81  & 2  & 97.6 \\
                         & E3 & 188 & 192 & 4  & 97.9 \\
      009 (16:35--17:05) & S3 & 104 & 90  & 14 & 86.5 \\
                         & E3 & 204 & 207 & 3  & 98.5 \\
      027 (01:35--02:05) & S3 & 11  & 13  & 2  & 81.8 \\
                         & E3 & 10  & 10  & 0  & 100.0 \\
      \midrule
      \multicolumn{5}{l}{\textbf{Overall (mean of the six accuracies)}} & \textbf{93.7} \\
      \bottomrule
    \end{tabular}
    \begin{tablenotes}
      \footnotesize
      \item Accuracy = $1 - |$LiDAR $-$ ground truth$|$ / ground truth $\times$ 100.
      \item SUMO replay counts are identical to LiDAR counts across all recordings; this table validates the LiDAR input layer against ground truth.
      \item Recordings 001, 018, and 039 were not camera-validated (no ground truth).
    \end{tablenotes}
  \end{threeparttable}
\end{table*}

\subsection{Trajectory replay on the network}
\label{sec:replay}
To check that the network matches where vehicles actually drive, each recorded trajectory was replayed in SUMO on the final network, and the replayed position was compared with the LiDAR detection at every 0.1\,s step (Table~\ref{tab:replay}). All six recordings use the same network without adjustment. Of 3{,}032 tracks, 3{,}014 (99.4\,\%) complete the replay. The position offset is 0.76--0.99\,m RMSE per recording, and 95\,\% of samples lie within 1.9\,m, just over half a lane width. The offset is not a measure of LiDAR accuracy, since it includes the normal lateral movement of vehicles within a lane.

\begin{table}[htbp]
  \centering
  \caption{Trajectory replay per recording on the final network}
  \label{tab:replay}
  \setlength{\tabcolsep}{8pt}
  \begin{tabular}{@{}lccc@{}}
    \toprule
    Recording & Completed tracks & RMSE offset (m) & 95th pct. offset \\
    \midrule
    000 & 597/602 & 0.76 & 1.48 \\
    001 & 590/590 & 0.80 & 1.50 \\
    009 & 611/619 & 0.99 & 1.86 \\
    018 & 481/483 & 0.95 & 1.80 \\
    027 & 312/312 & 0.86 & 1.77 \\
    039 & 423/426 & 0.93 & 1.85 \\
    \bottomrule
  \end{tabular}
\end{table}

\subsection{Waiting Time Extraction in SUMO}
\label{sec:sumo_delay}
Replayed vehicles operate as SUMO vehicles, enabling direct standard TraCI queries without additional LiDAR processing. The per-vehicle waiting time analysis presented here illustrates this interface capability and not field validation of traffic delay. SUMO provides two waiting-time quantities per vehicle \citep{sumo_2026}. \texttt{getWaitingTime(vehID)} returns the time in seconds a vehicle has spent below 0.1\,m/s since it last moved faster than that speed, so the counter resets to zero whenever the vehicle moves. \texttt{getAccumulatedWaitingTime(vehID)} collects the waiting time of the vehicle over a time interval set by the \texttt{--waiting- time-memory} option, without resetting on movement.

The default \texttt{--waiting-time-memory} of 100\,s is used, which exceeds the longest track duration in recording 009 (84.6\,s) and ensures no waiting time is omitted from the cumulative metric. This value is queried as the vehicle exits the simulation.

\begin{table}[t]
  \centering
  \caption{Mean Accumulated Waiting Time from the SUMO Replay (recording009)}
  \label{tab:sumo_wait}
 \setlength{\tabcolsep}{8pt}
 \begin{tabular}{@{}lccc@{}}
      \toprule
      Approach & Mean waiting time (s) & N (vehicles) \\
      \midrule
      S3 & 14.0 &  88 \\
      E3 &  2.3 & 204 \\
      N3 &  6.1 &  64 \\
      W4 &  2.0 & 255 \\
      \bottomrule
    \end{tabular}
\end{table}

Green share is the fraction of the recording during which at least one signal group serving the street is green, computed from the \texttt{/obu/spat/phases} messages recorded by the roadside unit. The pattern across approaches follows the signal phasing. In the SPaT record of recording 009, a Market Street phase (serving E3 and W4) is green for 64\,\% of the time, against 21\,\% for the Dudley Street phases (serving S3 and N3). E3 and W4 carry the most vehicles (204 and 255) yet show the lowest mean waiting times (2.3 and 2.0\,s) and S3 and N3 carry fewer vehicles (88 and 64) but show higher waits (14.0 and 6.1\,s), consistent with the green-share difference. S3 and N3 share the same phase share, yet S3 vehicles stop more often (66\% against 33\%), so green share alone does not explain the difference between them.

\section{Limitations}
\label{limit}
The framework operates as a kinematic one-way data flow, from the recorded intersection to the model, offline. Each vehicle follows its recorded trajectory regardless of simulated conflicts, and signal states in SUMO are not enforced on replayed vehicles, so the framework cannot yet evaluate a changed signal plan or an intervention. Future work will add reactive agents alongside the kinematic replays and consider near live streaming.

\section{Conclusion}
This paper presented a sensor-anchored digital twin pipeline for a signalized intersection, implemented here at the digital-shadow level (offline, one-way). Using fixed roadside LiDAR, it builds a single SUMO network of the East Market Street and Dudley Street intersection in Greensboro, North Carolina, pooling six 30-minute recordings into a single set of lane, stop-bar, and junction geometry with limited manual adjustment. All six recordings replay on this one network: 3{,}014 of 3{,}032 trajectories (99.4\,\%) complete the replay, with a position offset of 0.76--0.99\,m RMSE per recording and 95\,\% of samples within 1.9\,m. LiDAR counting accuracy against manual camera counts is 93.7\,\% (the mean of the six approach--recording accuracies over three recordings). Waiting times extracted from the replay of the 16:35 recording are longest on the Dudley approaches, which receive 21\,\% of the cycle as green, and shortest on the Market approaches, which receive 64\,\%, consistent with the measured SPaT. The result is a reproducible digital record of observed intersection behavior, a starting point for signal timing evaluation, conflict analysis, and infrastructure-to-vehicle intervention studies once reactive agents and a live data stream are added.

\section*{Acknowledgments}
The authors would like to acknowledge the support of the City of Greensboro, which facilitated the installation of equipment at the smart intersection and provided technical assistance throughout this research.

\section*{Funding}
The authors would like to acknowledge the support from the U.S. Department of Transportation (USDOT) University Transportation Center (UTC) Program through the Center for Rural and Regional Connected Communities (CR2C2) via Grant No.\ 69A3552348304, NSF Grants Nos. 2131080, 2242812, 2200457, 2234920, Yale ASCEND Program, and USDOT Federal Motor Carrier Safety Administration Award Identification Number 69A3602641756MHP0NC.

\section*{Data availability}
The data used in this study were obtained from our smart intersection testbed at Greensboro, NC, USA. Data may be made available upon reasonable request, subject to the lab data-use restrictions.

\bibliographystyle{unsrt}  
\bibliography{references}

@article{lefevre2014,
  author  = {Lef\`{e}vre, St\'{e}phane and Vasquez, Dizan and Laugier, Christian},
  title   = {A Survey on Motion Prediction and Risk Assessment for Intelligent Vehicles},
  journal = {ROBOMECH Journal},
  volume  = {1},
  number  = {1},
  year    = {2014},
  doi     = {10.1186/s40648-014-0001-z}
}

@article{so2015,
  author  = {So, Jaehyun and Dedes, George and Park, Byungkyu and
             Hosseinyalamdary, Siavash and Grejner-Brzezinska, Dorota},
  title   = {Development and Evaluation of an Enhanced Surrogate Safety
             Assessment Framework},
  journal = {Transportation Research Part C: Emerging Technologies},
  volume  = {50},
  pages   = {51--67},
  year    = {2015},
  doi     = {10.1016/j.trc.2014.10.004}
}

@article{wang2025,
  author  = {Wang, Tao and Xiao, Dexin and Xu, Xiaolin and Yuan, Quan},
  title   = {A Survey on Vehicle Trajectory Prediction Procedures for
             Intelligent Driving},
  journal = {Sensors},
  volume  = {25},
  number  = {16},
  pages   = {5129},
  year    = {2025},
  doi     = {10.3390/s25165129}
}

@article{li2023,
  author  = {Li, Xiao and G\"{u}ven\c{c}, Levent and G\"{u}ven\c{c}, Bilin Aksun},
  title   = {Vehicle State Estimation and Prediction for Autonomous Driving
             in a Round Intersection},
  journal = {Vehicles},
  volume  = {5},
  number  = {4},
  pages   = {1328--1352},
  year    = {2023},
  doi     = {10.3390/vehicles5040073}
}

@article{li2024,
  author  = {Li, Hao and Roncoli, Claudio and Ju, Yanni},
  title   = {A {Helly} Model-Based {MPC} Control System for Jam-Absorption
             Driving Strategy against Traffic Waves in Mixed Traffic},
  journal = {Applied Sciences},
  volume  = {14},
  number  = {4},
  pages   = {1424},
  year    = {2024},
  doi     = {10.3390/app14041424}
}

@article{liang2025,
  author  = {Liang, Zheng and Wang, Jianing and Zhang, Tao and Yong, Xin},
  title   = {{DTTF-Sim}: A Digital Twin-Based Simulation System for
             Continuous Autonomous Driving Testing},
  journal = {Sensors},
  volume  = {25},
  number  = {11},
  pages   = {3447},
  year    = {2025},
  doi     = {10.3390/s25113447}
}

@misc{ye2021,
  author = {Ye, Fei and Zhang, Shen and Wang, Pin and Chan, Ching-Yao},
  title  = {A Survey of Deep Reinforcement Learning Algorithms for Motion
            Planning and Control of Autonomous Vehicles},
  year   = {2021},
  doi    = {10.48550/arxiv.2105.14218}
}

@article{huch2023,
  author  = {Huch, Sebastian and Scalerandi, Luca and Rivera, Esteban and
             Lienkamp, Markus},
  title   = {Quantifying the {LiDAR} Sim-to-Real Domain Shift: A Detailed
             Investigation Using Object Detectors and Analyzing Point Clouds
             at Target-Level},
  journal = {IEEE Transactions on Intelligent Vehicles},
  volume  = {8},
  number  = {4},
  pages   = {2970--2982},
  year    = {2023},
  doi     = {10.1109/tiv.2023.3251650}
}

@misc{han2023,
  author = {Han, Yushan and Zhang, Hui and Li, Huifang and Jin, Yidan and
            Lang, Congyan and Li, Yidong},
  title  = {Collaborative Perception in Autonomous Driving: Methods,
            Datasets and Challenges},
  year   = {2023},
  doi    = {10.48550/arxiv.2301.06262}
}

@misc{xu2023,
  author = {Xu, Runsheng and others},
  title  = {{V2V4Real}: A Real-World Large-Scale Dataset for
            Vehicle-to-Vehicle Cooperative Perception},
  year   = {2023},
  doi    = {10.48550/arxiv.2303.07601}
}

@inproceedings{johnson2017,
  author    = {Johnson-Roberson, Matthew and Barto, Charles and Mehta, Rounak and
               Sridhar, Siddhesh Nandan and Rosaen, Karl and Vasudevan, Ram},
  title     = {Driving in the Matrix: Can Virtual Worlds Replace Human-Generated Annotations for Real World Tasks?},
  booktitle = {Proceedings of the IEEE International Conference on Robotics and Automation (ICRA)},
  pages     = {746--753},
  year      = {2017},
  doi       = {10.1109/icra.2017.7989092}
}

@inproceedings{kong2023,
  author    = {Kong, Xianghao and Jiang, Wentao and Jia, Jian and Shi, Yuheng
               and Xu, Runsheng and Liu, Si},
  title     = {{DUSA}: Decoupled Unsupervised Sim2Real Adaptation for
               Vehicle-to-Everything Collaborative Perception},
  booktitle = {Proceedings of the 31st ACM International Conference on
               Multimedia},
  pages     = {1943--1954},
  year      = {2023},
  doi       = {10.1145/3581783.3611948}
}

@article{zhang2019trr,
  author  = {Zhang, Zhenyao and Zheng, Jianying and Xu, Hao and Wang, Xiang},
  title   = {Vehicle Detection and Tracking in Complex Traffic Circumstances
             with Roadside {LiDAR}},
  journal = {Transportation Research Record},
  volume  = {2673},
  number  = {9},
  pages   = {62--71},
  year    = {2019},
  doi     = {10.1177/0361198119844457}
}

@article{zhang2022counting,
  author  = {Zhang, Tianya and Jin, Peter J.},
  title   = {Roadside LiDAR Vehicle Detection and Tracking Using Range and Intensity Background Subtraction},
  journal = {Journal of Advanced Transportation},
  year    = {2022},
  volume  = {2022},
  pages   = {1--14},
  doi     = {10.1155/2022/2771085}
}

@article{schrader2024,
  author  = {Schrader, Maxwell and Hainen, Alexander and Bittle, Joshua},
  title   = {Extracting Vehicle Trajectories from Partially Overlapping
             Roadside Radar},
  journal = {Sensors},
  volume  = {24},
  number  = {14},
  pages   = {4640},
  year    = {2024},
  doi     = {10.3390/s24144640}
}

@misc{sumo_2026,
  author= {{Eclipse SUMO Development Team}},
  title = {{TraCI} Vehicle Domain: \texttt{getAccumulatedWaitingTime}},
  howpublished = {Eclipse SUMO TraCI Python API Documentation},
  year         = {2026},
  url          = {https://sumo.dlr.de/pydoc/traci/_vehicle.html#VehicleDomain.getAccumulatedWaitingTime},
  note         = {Accessed: July 2026}
}

@article{kritzinger2018,
author = {Werner Kritzinger and Matthias Karner and Georg Traar and Jan Henjes and Wilfried Sihn},
title = {Digital Twin in manufacturing: A categorical literature review and classification},
journal = {IFAC-PapersOnLine},
volume = {51},
number = {11},
pages = {1016-1022},
year = {2018},
note = {16th IFAC Symposium on Information Control Problems in Manufacturing INCOM 2018},
issn = {2405-8963},
doi = {https://doi.org/10.1016/j.ifacol.2018.08.474}
}

@article{douthwaite2021,
author = {Douthwaite, J.A. and Lesage, B. and Gleirscher, Mario and Calinescu, R. and Aitken, Jonathan and Alexander, R. and Law, James},
year = {2021},
month = {12},
pages = {758099},
title = {A Modular Digital Twinning Framework for Safety Assurance of Collaborative Robotics},
volume = {8},
journal = {Frontiers in Robotics and AI},
doi = {10.3389/frobt.2021.758099}
}

@article{semeraro2021,
author = {Semeraro, Concetta and Lezoche, Mario and Panetto, Hervé and Dassisti, Michele},
year = {2021},
month = {05},
pages = {},
title = {Digital Twin Paradigm: A Systematic Literature Review},
volume = {130},
journal = {Computers in Industry},
doi = {10.1016/j.compind.2021.103469}
}

@ARTICLE{saracco2019,
  author={Saracco, Roberto},
  journal={Computer}, 
  title={Digital Twins: Bridging Physical Space and Cyberspace}, 
  year={2019},
  volume={52},
  number={12},
  pages={58-64},
  doi={10.1109/MC.2019.2942803}}

@article{ladj2021,
author = {Ladj, Asma and Wang, Zhiqiang and Meski, Oussama and Belkadi, Farouk and Ritou, Mathieu and Da Cunha, Catherine},
year = {2020},
month = {08},
pages = {},
title = {A knowledge-based Digital Shadow for machining industry in a Digital Twin perspective},
volume = {58},
journal = {Journal of Manufacturing Systems},
doi = {10.1016/j.jmsy.2020.07.018}
}

@article{huzzat2025,
title = {A comprehensive review of Digital Twin technologies in smart cities},
journal = {Digital Engineering},
volume = {4},
pages = {100040},
year = {2025},
issn = {2950-550X},
doi = {https://doi.org/10.1016/j.dte.2025.100040},
url = {https://www.sciencedirect.com/science/article/pii/S2950550X25000068},
author = {Annysha Huzzat and Alagan Anpalagan and Ahmed S. Khwaja and Isaac Woungang and Ali A. Alnoman and Anju S. Pillai}
}

@article{tao2026,
title = {Digital twin empowers urban digitalization: Driving intelligent and sustainable city development},
journal = {Digital Engineering},
volume = {8},
pages = {100097},
year = {2026},
issn = {2950-550X},
doi = {https://doi.org/10.1016/j.dte.2026.100097},
url = {https://www.sciencedirect.com/science/article/pii/S2950550X26000105},
author = {Fei Tao and Li Yi and Shuaiming Su and Ray Y. Zhong and Miroslaw Skibniewski and Ioannis Brilakis}
}

@article{jiang2024,
title = {Heterogeneous intensity-based DBSCAN (iDBSCAN) model for urban attention distribution in digital twin cities},
journal = {Digital Engineering},
volume = {2},
pages = {100014},
year = {2024},
issn = {2950-550X},
doi = {https://doi.org/10.1016/j.dte.2024.100014},
url = {https://www.sciencedirect.com/science/article/pii/S2950550X24000141},
author = {Yishuo Jiang and Qiwei Liu and Shuxuan Zhao and Tianhang Zhang and Xudong Fan and Ray Y. Zhong and George Q. Huang}
}

@article{fu2023,
author = {Fu, Hui and Zhao, Tuo and Chen, Yanghang and Yao, Yipeng and Leng, Jiewu},
title = {Framework and operation of digital twin smart freeway},
journal = {IET Intelligent Transport Systems},
volume = {17},
number = {3},
pages = {620-633},
doi = {https://doi.org/10.1049/itr2.12288},
url = {https://ietresearch.onlinelibrary.wiley.com/doi/abs/10.1049/itr2.12288},
year = {2023}
}

@article{kusic2023,
title = {A digital twin in transportation: Real-time synergy of traffic data streams and simulation for virtualizing motorway dynamics},
journal = {Advanced Engineering Informatics},
volume = {55},
pages = {101858},
year = {2023},
issn = {1474-0346},
doi = {https://doi.org/10.1016/j.aei.2022.101858},
url = {https://www.sciencedirect.com/science/article/pii/S1474034622003160},
author = {Krešimir Kušić and René Schumann and Edouard Ivanjko}
}

@misc{dasgupta2023,
      title={A Transportation Digital-Twin Approach for Adaptive Traffic Control Systems}, 
      author={Sagar Dasgupta and Mizanur Rahman and Abhay D. Lidbe and Weike Lu and Steven Jones},
      year={2023},
      eprint={2109.10863},
      archivePrefix={arXiv},
      primaryClass={physics.soc-ph},
      url={https://arxiv.org/abs/2109.10863}
}

@Article{afshari2025,
AUTHOR = {Afshari, Abolfazl and Lee, Joyoung and Besenski, Dejan},
TITLE = {A Digital Twin Platform for Real-Time Intersection Traffic Monitoring, Performance Evaluation, and Calibration},
JOURNAL = {Infrastructures},
VOLUME = {10},
YEAR = {2025},
NUMBER = {8},
ARTICLE-NUMBER = {204},
URL = {https://www.mdpi.com/2412-3811/10/8/204},
ISSN = {2412-3811},
DOI = {10.3390/infrastructures10080204}
}

@article{qu2024,
author = {Qu, Qikai and Shen, Yongjun and Yang, Miaomiao and Zhang, Rui},
title = {Towards efficient traffic crash detection based on macro and micro data fusion on expressways: A digital twin framework},
journal = {IET Intelligent Transport Systems},
volume = {18},
number = {12},
pages = {2725-2743},
doi = {https://doi.org/10.1049/itr2.12498},
url = {https://ietresearch.onlinelibrary.wiley.com/doi/abs/10.1049/itr2.12498},
year = {2024}
}

@article{han2025,
author = {Yunpeng Han and Ruijie Bian and Xiangyu Meng},
title ={Improving a Regional-Scale Hurricane Evacuation Traffic Simulation Framework for Digital Twin Creation},
journal = {Transportation Research Record},
volume = {2679},
number = {10},
pages = {171-185},
year = {2025},
doi = {10.1177/03611981251341348},
URL = {    https://doi.org/10.1177/03611981251341348},
eprint = { https://doi.org/10.1177/03611981251341348}
}

@article{taiwo2026,
title = {Improved non-coverage annual average daily traffic estimation using openly available infrastructure data},
journal = {Digital Engineering},
volume = {10},
pages = {100113},
year = {2026},
issn = {2950-550X},
doi = {https://doi.org/10.1016/j.dte.2026.100113},
url = {https://www.sciencedirect.com/science/article/pii/S2950550X26000269},
author = {Ayobami Abiodun Taiwo and Bariat Shuaib and Gurcan Comert and Negash Begashaw and Justice {Adjei Owusu}},
}

\end{document}